\documentclass[journal]{IEEEtran}

\newtheorem{TT}{Theorem}
\newtheorem{CC}{Corollary}

\ifCLASSINFOpdf
\else
\fi

\ifCLASSOPTIONcompsoc
\usepackage[nocompress]{cite}
\else
\usepackage{cite}
\fi

\usepackage{amsmath}
\usepackage{amssymb}
\usepackage{graphicx}
\usepackage{epstopdf}
\usepackage{mathtools}
\usepackage{xcolor}

\begin{document}

\title{Fractional Order Chinese Remainder Theorem Using Precoded Remaindering}


\author{
  Xiang-Gen Xia, \IEEEmembership{Fellow}, \IEEEmembership{IEEE},  and Guangpu Guo, \IEEEmembership{Graduate Student Member}, \IEEEmembership{IEEE}

       \thanks{The authors are  with the Department of Electrical and Computer Engineering, University of Delaware, Newark, DE 19716, USA (e-mail:
        \{xianggen, guangpu\}@udel.edu).
This work was supported in part by the National Science Foundation (NSF)  of USA under Grant CCF 2246917. }

}

\date{}

\maketitle


\begin{abstract}
  In this paper, we propose a fractional order Chinese remainder theorem
  (Frac-CRT)
  using precoded remaindering. Different from the traditional CRT where
  integer multiple remainders (at least $2$ remainders)  
  are needed,  in Frac-CRT, only fractional multiple
  remainders  after precoding are used. We present a
  precoder design  and Frac-CRT where 
  $K$ integers can be uniquely determined simultaneously
  by only using $K+1$ remainders after precoding  for any $K>1$,
  and these $K$ integers are all larger than all the moduli. 
  Thus, one integer needs $1+\frac{1}{K}$ remainders to recover in average. 
    
\end{abstract}


\section{Introduction}\label{sec1}

In many practical applications, one may only obtain the remainder of
a positive integer modulo another positive integer called modulus, such as
wrapped phase. Clearly if the unknown integer is larger than
the modulus,  one is not able to uniquely determine the unknown 
integer from its remainder. In order to determine the unknown
 integer, its multiple remainders modulo multiple moduli are needed, and 
 Chinese remainder theorem (CRT) provides a unique solution
if the unknown integer is less than the least common multiple (lcm)
of all the moduli \cite{crt1} and has tremendous applications in many areas
\cite{crt1, app1, app2, app3, app4, app5, app6, app7, app8, app9, app10}. 
In this case, one unknown integer needs integer multiple
remainders, i.e., one integer
needs at least two remainders. 

In this paper we are interested in the following question. Is it possible
to determine an unknown integer from a fractional multiple
of remainders in average, where the unknown
integer is larger than all the moduli? For example, can we use
$3$ remainders from $3$ modulo operations to uniquely determine
$2$ unknown integers that are  larger than all the moduli?
This paper positively answers this question by proposing
a fractional order CRT (Frac-CRT) and using precoding before
modulo operations called precoded remaindering.
To do so, we present a concrete precoder design of size $(K+1)\times K$
and also a Frac-CRT algorithm for any $K>1$.
This means that one unknown integer, which is larger than
all the moduli,
can be uniquely determined by using $1+\frac{1}{K}$
remainders  in average.
With Frac-CRT, it is expected to
use less remainders  to determine large
integers, which may have potential applications in, for example,
sensor networks and distributed storage \cite{app3}.

This paper is organized as follows. In Section \ref{sec2}, we
first formulate the problem of interest and then propose a general
precoding for Frac-CRT. 
In Section \ref{sec3}, we present a design for two integers with three
modulo operations after a $3\times 2$ precoding on the two input integers.
We show that
with the proposed design, two integers within  a range that
is larger than all the moduli
can be uniquely determined from $3$ remainders.
We also present the corresponding
determination algorithm. In Section \ref{sec4},
we generalize the design in Section \ref{sec3} from two input integers
to any number of input integers. 
  In Section \ref{sec5}, we conclude this paper.

\section{Precoded Remaindering, Problem Formulation, and Frac-CRT}\label{sec2}

Suppose we want to determine
$K_1$ non-negative integers, $N_1,N_2,..., N_{K_1}$,
from their remainders $r_i=N_i$ mod $M$, $i=1,2,...,K_1$,
where $M$ is a modulus and is a positive integer.
If any $N_i$ is not smaller than $M$, then $N_i$ cannot be uniquely
determined from its remainder $r_i$. In this case, in order to still
uniquely determine $N_i$, one needs to have at least two remainders
of $N_i$ modulo two moduli $M_1$ and $M_2$ and $N_i$ needs to be smaller than
the lcm of $M_1$ and $M_2$, i.e., $N_i<\mbox{lcm}(M_1,M_2)$
and then
CRT provides a solution, if $\mbox{lcm}(M_1,M_2)>\mbox{ max}\{M_1,M_2\}$. 
Therefore, if all the $K_1$ unknown integers $N_1,N_2,...,N_{K_1}$ are
greater than or equal to 
$M$, one needs to have at least $2$ remainders from each $N_i$
modulo two moduli and thus $2K_1$ remainders  
 to determine  the $K_1$ unknown
integers. 

The {\em problem of interest} in this paper is: is there any design such that
one is able to uniquely determine these $K_1$ unknown integers
from $K_2$ remainders and modulo operations of moduli not
greater than $M$, where  
$K_2<2K_1$?

We now propose a precoded remaindering to deal with the above problem as follows. Let ${\bf N}=(N_1,N_2,\cdots,N_{K_1})^T$ be the vector of
the $K_1$ unknown integers, where $^T$ denotes the transpose.  
Let ${\bf G}$ be the following $K_2\times K_1$ precoding matrix
\begin{equation}\label{1}
  {\bf G}=(g_{ji})_{1\leq j\leq K_2, 1\leq i\leq K_1}, 
\end{equation}
where all entries $g_{ji}$ are integers.  
Let $\tilde{\bf N}=(\tilde{N}_1,\tilde{N}_2,\cdots,\tilde{N}_{K_2})^T$ be the following $K_2\times 1$ precoded vector
of integer entries
\begin{equation}\label{2}
  \tilde{\bf N}={\bf GN}.
\end{equation}
For each $j$, $1\leq j\leq K_2$, let $\tilde{r}_j$ be the remainder
of $\tilde{N}_j$ modulo a modulus $M_j$, i.e.,
\begin{equation}\label{3}
  \tilde{r}_j= \tilde{N}_j \mbox{ mod }M_j,
\end{equation}
where the modulus $M_j$ is a positive integer and $M_j\leq M$.

The problem now is how to uniquely determine the original unknown
integers $N_i$, $1\leq i\leq K_1$, from these $K_2$ remainders
$\tilde{r}_j$ and moduli $M_j$,  $1\leq j\leq K_2$,
where the unknown integers $N_j$, $1\leq j\leq K_1$, may be larger
than all the moduli.
For a fixed set of moduli,  $M_1,M_2,...,M_{K_2}$, a solution for this
problem  is named fractional order CRT (Frac-CRT) in this paper. 

In order to see a possible solution to the above problem, let us consider
the $K_2\times K_1$ precoder matrix ${\bf G}$ in (\ref{1})
first and clearly we need the condition $K_2>K_1$,
otherwise the same as or less number of remainders than
the unknown integers always introduce modulo ambiguity
when these unknown integers are larger than
the moduli. 
If a $K_1\times K_1$ submatrix ${\bf G}_1$ of
${\bf G}$ with row indices
$1\leq j_1<j_2<\cdots<j_{K_1}\leq K_2$ as  
$$
{\bf G}_1=(g_{j_1i},g_{j_2i},\cdots, g_{j_{K_1}i})^T_{1\leq i\leq K_1}
$$
is unimodular \cite{PPV}, i.e., its determinant absolute
value is $1$,  $|\mbox{det}({\bf G}_1)|=1$,
then the inverse ${\bf G}_1^{-1}$ of ${\bf G}_1$ is also
an integer matrix, i.e., its entries are all integers. In this case,
we have
\begin{equation}\label{4}
  {\bf N} =
  {\bf G}_{1}^{-1}(\tilde{N}_{j_1},\tilde{N}_{j_2},\cdots, \tilde{N}_{j_{K_1}})^T.
\end{equation}
Thus, letting ${\bf F}_1={\bf G}_1^{-1}=(f_{ij})$ and with the remainders
$\tilde{r}_{j_k}=\tilde{N}_{j_k}$ mod $M_{j_k}$, $1\leq k\leq K_1$,
equation (\ref{4}) can be rewritten as 
\begin{equation}\label{5}
  {\bf N} ={\bf F}_1 {\bf M}_1
  \tilde{\bf n}_1
  +{\bf F}_1\tilde{\bf r}_1,
\end{equation}
where 
\begin{equation}\label{555}
  {\bf M}_1=\mbox{diag}(M_{j_1},M_{j_2},\cdots,M_{j_{K_1}})
\end{equation}
is the diagonal matrix with $M_{j_k}$, $1\leq k\leq K_1$,
on its diagonals,     and 
$\tilde{\bf n}_1$ is the folding integer vector of
$\tilde{\bf N}_1=(\tilde{N}_{j_1},\tilde{N}_{j_2},\cdots,\tilde{N}_{j_{K_1}})^T$
modulo diagonal modulus
matrix ${\bf M}_1$, and
$\tilde{\bf r}_1=
(\tilde{r}_{j_1},\tilde{r}_{j_2},\cdots, \tilde{r}_{j_{K_1}})^T$.
By properly designing the precoder ${\bf G}$
for given
moduli $M, M_1, M_2,...,M_{K_2}$, we will be able to rewrite
(\ref{5}) into another vector congruence equation
\begin{equation}\label{55}
  {\bf N} =\hat{\bf M}_1  {\bf n}_1 +{\bf r}_1,
\end{equation}
where 
\begin{equation}\label{66}
 \hat{\bf M}_1=
 \mbox{diag}(\hat{M}_{j_1},\hat{M}_{j_2},\cdots, \hat{M}_{j_{K_1}}),
\end{equation}
 $\hat{M}_{j_i}$, $1\leq i\leq K_1$, are some new moduli, and 
${\bf n}_1$  is the folding integer vector modulo 
 diagonal modulus matrix $\hat{\bf M}_1$, 
 and ${\bf r}_1$ is the remainder vector of vector
 ${\bf F}_1\tilde{\bf r}_1$ modulo
  $\hat{\bf M}_1$. 
Clearly, ${\bf n}_1$ and  ${\bf r}_1$
are determined by the remainders $\tilde{r}_{j_k}$ after precoding  
and the folding
integers of precoded outputs
$\tilde{N}_{j_k}$ modulo $M_{j_k}$, 
and also moduli $M_{j_k}$ and  matrix ${\bf F}_1$.
Details
of design examples can be seen in next section.

If there are multiple different $K_1\times K_1$ unimodular
submatrices ${\bf G}_j$, $j=1,..., J$,
of matrix ${\bf G}$, then for each $j$, $j=1,2,...,J$,  
replacing ${\bf F}_1$  in (\ref{5})  by ${\bf F}_j={\bf G}_j^{-1}$
we may obtain
the $j$th vector congruence equation similar to (\ref{55}) as 
\begin{equation}\label{6}
  {\bf N} =\hat{\bf M}_j {\bf n}_j +{\bf r}_j,
\end{equation}
where 
 ${\bf n}_j$ is the folding integer vector
and ${\bf r}_j$ is the remainder vector
of vector ${\bf F}_j\tilde{\bf r}_j$ modulo the $j$th diagonal
modulus matrix
\begin{equation}\label{7}
\hat{\bf M}_j= 
\mbox{diag}(\hat{M}_{j_1},\hat{M}_{j_2},\cdots,\hat{M}_{j_{K_1}}),
\end{equation}
where $\tilde{\bf r}_j=
(\tilde{r}_{j_1},\tilde{r}_{j_2},\cdots, \tilde{r}_{j_{K_1}})^T$, 
and  indices $j_k$, $1\leq j_1<j_2<\cdots<j_{K_1}\leq K_2$, 
are  the indices of rows of submatrix ${\bf G}_j$ in matrix ${\bf G}$
and thus depend on $j$. 
 With
(\ref{6}) and a careful design of the precoding matrix ${\bf G}$,
we may be able to obtain a system of $J$ congruence equations for each unknown
integer $N_i$ and thus the traditional CRT can be applied within a
determinable
range, called \emph{dynamic range},
of $N_i$ larger than the original modulus $M$
before precoding
and every modulus $M_j$ after precoding.
Such concrete designs are 
 presented  next.

\section{Frac-CRT for Two Integers}\label{sec3}
In this section, we propose a design and a Frac-CRT
for the case of $K_1=2$ and $K_2=3$, and also a precoder design
of $3\times 2$ integer matrix ${\bf G}$ in (\ref{1}).

Consider that the original modulus before precoding is
$M=P_1P$  with two positive integers $P_1$ and
$P$. Let the $3$ moduli after the precoding
be $M_1=M_2=M$ and $M_3=P_1 P_2 P_3\leq M$ for
two positive integers $P_2>1$ and $P_3>1$. In this case,
$P_2P_3\leq P$. 
Assume
$P_2$ and $P_3$ are co-prime, i.e., $(P_2,P_3)=1$, and
$P$ and $P_2P_3$ are co-prime as well, i.e., $(P, P_2P_3)=1$.

Define the precoder ${\bf G}$ in (\ref{1}) and (\ref{2}) as
\begin{equation}\label{3.1}
  {\bf G}=\left( \begin{array}{cc}
    g_{11} & g_{12}\\
    g_{21} & g_{22}\\
    P_3 & P_2
  \end{array}\right),
  \end{equation}
and
\begin{equation}\label{3.2}
  {\bf G}_1=\left( \begin{array}{cc}
    g_{11} & g_{12}\\
    g_{21} & g_{22}
  \end{array}\right) \,\,\mbox{  and  }\,\,
    {\bf G}_2=\left( \begin{array}{cc}
    g_{21} & g_{22}\\
    P_3 & P_2
    \end{array}\right),
  \end{equation}
and the determinants of the
$2\times 2$ integer matrices ${\bf G}_1$ and ${\bf G}_2$ are both $1$,
i.e., $\mbox{det}({\bf G}_1)=\mbox{det}({\bf G}_2)=1$. 

We next derive (\ref{6}) with $J=2$ and 
 a system of $2$ congruence equations
for each $N_i$ and then use CRT to determine $N_i$.

Let
\begin{equation}\label{3.3}
  \tilde{N}_j=\tilde{n}_j M_j+\tilde{r}_j,
\end{equation}
where $0\leq \tilde{r}_j<M_j$ is the remainder of $\tilde{N}_j$ modulo
$M_j$, $\tilde{n}_j$ is the folding integer,  and  $1\leq j\leq 3$.

With ${\bf G}_1$, since $M_1=M_2=M$ and $\mbox{det}({\bf G}_1)=1$, from
(\ref{5})-(\ref{66}) and (\ref{3.3}) we obtain
\begin{align}
  N_1 & =  g_{22}\tilde{N}_1-g_{12}\tilde{N}_2 \nonumber\\
  & = (g_{22}\tilde{n}_1-g_{12}\tilde{n}_2)M+g_{22}\tilde{r}_1-g_{12}\tilde{r}_2
  \nonumber\\
  & =  n_{11} M +r_{11}=n_{11}P_1P+r_{11},\label{3.4}
\end{align}
where $r_{11}$ is the remainder of $g_{22}\tilde{r}_1-g_{12}\tilde{r}_2$
  modulo $M$, i.e., 
\begin{equation}\label{3.5}
  r_{11}\stackrel{\Delta}{=} g_{22}\tilde{r}_1-g_{12}\tilde{r}_2 \mbox{  mod } M,
\end{equation}
and $n_{11}$ is the folding integer.

Similarly, $N_2$ can be written as
\begin{equation}\label{3.6}
  N_2= n_{21} M+r_{21}=n_{21}P_1P+r_{21},
  \end{equation}
where $r_{21}$  is the remainder of $-g_{21}\tilde{r}_1+g_{11}\tilde{r}_2$
modulo $M$, i.e.,
\begin{equation}\label{3.7}
  r_{21}\stackrel{\Delta}{=} - g_{21}\tilde{r}_1+g_{11}\tilde{r}_2 \mbox{  mod } M,
\end{equation}
and $n_{21}$ is the folding integer.

With ${\bf G}_2$, since $M_2=M=P_1P$ and $M_3=P_1P_2P_3$
and $\mbox{det}({\bf G}_2)=1$, similarly, to obtain (\ref{6}) we have
\begin{align}
  N_1 & = P_2\tilde{N}_2-g_{22}\tilde{N}_3 \nonumber\\
  & =  (\tilde{n}_2 P -g_{22}\tilde{n}_3 P_3)P_1P_2
        +P_2\tilde{r}_2-g_{22}\tilde{r}_3\nonumber\\
  & =  n_{12}P_1P_2 +r_{12},\label{3.8}
\end{align}
where $r_{12}$ is the remainder of $P_2\tilde{r}_2-g_{22}\tilde{r}_3$
modulo $P_1P_2$, i.e.,
\begin{equation}\label{3.9}
  r_{12} \stackrel{\Delta}{=}
  P_2\tilde{r}_2-g_{22}\tilde{r}_3 \mbox{ mod } P_1P_2, 
\end{equation}
and $n_{12}$ is the folding integer.

Similarly, $N_2$ can be written as
\begin{align}
  N_2 & = -P_3\tilde{N}_2+g_{21}\tilde{N}_3 \nonumber\\
  & =  (-\tilde{n}_2 P +g_{21}\tilde{n}_3 P_2)P_1P_3
        -P_3\tilde{r}_2+g_{21}\tilde{r}_3\nonumber\\
  & =  n_{22}P_1P_3 +r_{22},\label{3.10}
\end{align}
where $r_{22}$ is the remainder of $-P_3\tilde{r}_2+g_{21}\tilde{r}_3$ 
modulo $P_1P_3$, i.e.,
\begin{equation}\label{3.11}
  r_{22}\stackrel{\Delta}{=}
  -P_3\tilde{r}_2+g_{21}\tilde{r}_3 \mbox{ mod } P_1P_3,
\end{equation}
and $n_{22}$ is the folding integer.

Thus, 
for the unknown $N_1$ we have
two new congruence equations  (\ref{3.4}) and (\ref{3.8})
with two new moduli $P_1P$ and $P_1P_2$, respectively.
Therefore, applying the CRT to these
two congruence equations, $N_1$ can be uniquely determined
from the two new remainders $r_{11}$ in (\ref{3.5}) and $r_{12}$ in
(\ref{3.9}) if $N_1<$lcm$(P_1P, P_1P_2)=PP_1P_2=MP_2>M$, i.e.,
the dynamic range of $N_1$ is $MP_2=PP_1P_2$. 

Similarly, for the unknown $N_2$ we have two new congruence equations
(\ref{3.6}) and (\ref{3.10}) with two new moduli $P_1P$ and $P_1P_3$,
respectively. The unknown $N_2$ can be uniquely determined
from the two new remainders $r_{21}$ in (\ref{3.7}) and $r_{22}$ in
(\ref{3.11}) if $N_2<$lcm$(P_1P, P_1P_3)=PP_1P_3=MP_3>M$, i.e.,
the dynamic range of $N_2$ is $MP_3=PP_1P_3$. 
This proves the following theorem.

\begin{TT}\label{thm1}
  The dynamic ranges of two integers $N_1$ and $N_2$ are $MP_2$ and $MP_3$,
  respectively, for the above Frac-CRT with the $3\times 2$
  precoder ${\bf G}$ in
  (\ref{3.1}) and the three remainders $\tilde{r}_j$ of $\tilde{N}_j$
   modulo $M_j$, $j=1,2,3$, where $M_1=M_2=M=P_1P$, 
  $M_3=P_1P_2P_3$, and  $P_2P_3\leq P$, $P_2$ and $P_3$ are co-prime,
  and $P$ and $P_2P_3$ are co-prime.
 \end{TT}

Since $P\geq P_2P_3\geq \mbox{ max}\{P_2,P_3\}$, we immediately have the following
corollary.

\begin{CC}\label{cor1}
  The dynamic ranges of $N_1$ and $N_2$ for the above Frac-CRT
  are larger than all the moduli $M, M_1, M_2, M_3$.
\end{CC}

Thus, to positively answer the question in Section \ref{sec2}
for $K_1=2$ and $K_2=3$, what remains is to construct a 
$3\times 2$ precoder ${\bf G}$ in (\ref{3.1}) such that the determinant
values of the two $2\times 2$ submatrices 
${\bf G}_1$ and ${\bf G}_2$ in (\ref{3.2}) are $1$.
Since $P_2$ and $P_3$
are co-prime, there exist integers $q_1$ and $q_2$ such that
$$
q_1P_2+q_2P_3=1.
$$
One simple example of the required precoder ${\bf G}$ is
\begin{equation}\label{3.12}
   {\bf G}=\left( \begin{array}{cc}
     -P_3 & -P_2\\
    q_1 & -q_2\\
    P_3 & P_2
  \end{array}\right).
  \end{equation}
Note that for this precoder,
although ${\bf G}_1$ and ${\bf G}_2$ both have determinant values $1$,
the third $2\times 2$ submatrix
$$
{\bf G}_3=\left( \begin{array}{cc}
  -P_3 & -P_2\\
  P_3 & P_2
\end{array}
\right)
$$
does not have full rank, but it does not matter to
the above Frac-CRT.

From the above analysis, we have the following determination algorithm for
$N_1$ and $N_2$.
\\

\noindent
    {\bf Frac-CRT Algorithm}

    \begin{itemize}
      \item[]Step 1. Input the  remainders $\tilde{r}_j$ modulo
        $M_j$ of the precoded output $\tilde{N}_j$, $j=1,2,3$.
      \item[]Step 2. Compute the remainders $r_{ij}$ for $i,j=1,2$,
        in (\ref{3.5}),
        (\ref{3.7}), (\ref{3.9}), and   (\ref{3.11}).
      \item[]Step 3. From the two congruence equations (\ref{3.4}) and
        (\ref{3.8}) for $N_1$ and the
        two congruence equations (\ref{3.6}) and (\ref{3.10})
        for $N_2$, apply CRT to determine
        $N_1$ and $N_2$, respectively.
        \end{itemize}

    For the two congruence equations (\ref{3.4}) and (\ref{3.8}) for $N_1$, the two new moduli are $P_1P$ and $P_1P_2$,
    and for the two  congruence equations (\ref{3.6}) and (\ref{3.10}) for $N_2$, the two new moduli are $P_1P$ and $P_1P_3$.
    In both cases, the two moduli have a common factor $P_1$ that can be
    any positive integer in the above design.

    When $P_1=1$, the two new moduli in either case are co-prime from the design conditions in the beginning
    of this section. In this case, applying CRT to determine either $N_1$ or $N_2$ from the two systems of congruence equations does not have robustness.
    However, 
    in practical applications, the remainders $\tilde{r}_j$
    from the precoded outputs $\tilde{N}_j$ in (\ref{3}) may include errors,
    $1\leq j\leq K_2$. These errors may cause errors in the new remainders
    $r_{ij}$ in (\ref{3.5}), (\ref{3.7}) and (\ref{3.9}), (\ref{3.11}).
    The above non-robustness  means that even small
    errors in $r_{ij}$ may cause large
    errors in the
    reconstructions of $N_1$ when $N_1<PP_2$, and $N_2$ when $N_2<PP_3$,
    by using CRT to the congruence equations
    (\ref{3.4}), (\ref{3.8}) and (\ref{3.6}), (\ref{3.10}), respectively.

    In contrast, when $P_1>1$, the two new moduli in
    both cases have  common factor
    $P_1$ and the
    robust CRT developed in, for example,
    \cite{RCRT1, RCRT2, RCRT3, RCRT4, RCRT5, RCRT6},
    can be applied
    to the congruence equations (\ref{3.4}), (\ref{3.8}) and (\ref{3.6}), (\ref{3.10})
    to robustly determine $N_1$ 
    when $N_1<PP_1P_2$, and $N_2$ when $N_2<PP_1P_3$, respectively.
    This means that small errors in the
    remainders $r_{ij}$ in
    (\ref{3.5}), (\ref{3.7}) and (\ref{3.9}), (\ref{3.11}), which are
    caused from the errors in the 
    remainders $\tilde{r}_j$ of the precoded outputs $\tilde{N}_j$,
    $j=1,2,3$, produce small errors in the reconstructions
    of $N_1$ and $N_2$ by applying the robust CRT to 
    the congruence equations
    (\ref{3.4}), (\ref{3.8}) and (\ref{3.6}), (\ref{3.10}), respectively. 
    
    The second  remark we want to make here is as follows. In the above
    study, we only
    discussed the scalar modulo operations and CRT for scalar integer
    determinations, which correspond to the matrix modulo
    operations with diagonal modulus matrices as shown in
    (\ref{5}), (\ref{55}) and (\ref{6}). 
    They can be easily generalized to more general
    non-diagonal modulus matrices. 
    Then,  multi-dimensional CRT (MD-CRT) and robust MD-CRT
    developed in \cite{MD1, MD2, MD3} can be applied.

    The third remark is that the above design allows $3$ remainders
     being  enough to uniquely determine $2$ integers
    that are all larger than all the moduli. In other words, one integer
    only needs in average
    $1.5$ remainders to determine.
    This possibility is due to the flexibility of integer matrices with which
    one is able to design non-trivial multiple significantly different
    integer matrices of the same size that have
    integer inverse matrices as well, i.e., unimodular
    matrices. For example, in the $3\times 2$
    precoder ${\bf G}$ in (\ref{3.12}), there exist $2$ significantly different
    $2\times 2$ unimodular submatrices ${\bf G}_1$ and ${\bf G}_2$.
    This flexibility does not exist for scalar integers.

    The final remark is that, from the precoder design in (\ref{3.12}),
    we mentioned that its third $2\times 2$ submatrix ${\bf G}_3$ does
    not have full rank, and therefore is not unimodular. However, it is
    possible to have a $3\times 2$ integer matrix ${\bf G}$
    such that its all $3$
    different $2\times 2$ submatrices, i.e., ${\bf G}_1, {\bf G}_2, {\bf G}_3$,
    are unimodular. When all these $3$ submatrices are unimodular,
    for each integer $N_i$, there exist $3$ congruence equations with
    possibly $3$ new different moduli. Then, the question is whether
    these $3$ congruence equations can provide a larger dynamic range
    for $N_i$ by using CRT than that using $2$ congruence equations
    from $2$ unimodular submatrices ${\bf G}_1$ and ${\bf G}_2$ 
    as what is done in the design in this section.
    This will be an interesting
    future research problem. 

    \section{Frac-CRT for $K_1$ Integers and $K_2=K_1+1$}\label{sec4}

    We next want to generalize the $3\times 2$ precoder design in the
    preceding section from $K_1=2$ to a general $K_1$ with $K_2=K_1+1$.
    Let  $M_1=M_2=\cdots =M_{K_1}=M=P_1P$, and
    $M_{K_2}=P_1P_2\cdots P_{K_2}$, where $P, P_1, P_2, ...,P_{K_2}$
    are all positive integers.
    For $2\leq k\leq K_2$, let $P_k>1$ and  be co-prime with  
    $P$,  and $P_2P_3\cdots P_{K_2}\leq P$. 

    Let ${\bf G}_1$ and ${\bf G}_2$ be the upper and lower $K_1\times K_1$
    submatrices of precoder ${\bf G}$, respectively, with their inverses
    $$
    {\bf F}_1= {\bf G}_1^{-1}= (f_{ij}^{'}) \mbox{ and }
    {\bf F}_2={\bf G}_2^{-1} =(f_{ij}^{''}),
    $$
    where we assume that ${\bf G}_1$ and ${\bf G}_2$ are both unimodular. 
    Assume that matrix ${\bf F}_2$ has the following form 
    \begin{equation}\label{3.14}
        \left( \begin{array}{ccccc}
        P_2 f_{11} & P_2f_{12} & \cdots & P_2f_{1(K_1-1)} & f_{1K_1}\\
        P_3 f_{21} & P_3f_{22} & \cdots & P_3f_{2(K_1-1)} & f_{2K_1}\\
        \vdots      &  \vdots    & \vdots & \vdots          & \vdots\\
        P_{K_2}f_{K_11} &P_{K_2}f_{K_12} &\cdots & P_{K_2}f_{K_1(K_1-1)}
        & f_{K_1K_1}
      \end{array}\right),
    \end{equation}
    where $f_{ij}$ are all integers. 
    One  example of ${\bf F}_2$ is  the inverse of the submatrix ${\bf G}_2$ of precoder ${\bf G}$ in (\ref{3.12}). 

    To construct such a more general unimodular matrix $\boldsymbol F_2$,
we further assume that $P_2,P_3,\ldots,P_{K_2}$
are pairwise co-prime. Let $Q=P_2P_3\cdots P_{K_2}$.
Since  $P_2,P_3,\ldots,P_{K_2}$ are pairwise co-prime,
the greatest common divisor (gcd) of $K_1$ integers
$Q/P_{i+1}$, $1\leq i\leq K_1$,
is $1$. Thus, by the generalized B\'{e}zout's theorem \cite{BZ},
there exist integers $b_i$, $1\leq i\leq K_1$,
such that
\[
\sum_{i=1}^{K_1} b_i\frac{Q}{P_{i+1}}=1.
\]
One such design of $\boldsymbol F_2$ in \eqref{3.14} is
\[
\boldsymbol F_2=
\begin{pmatrix}
P_2 & 0 & \cdots & 0 & b_1\\
0 & P_3 & \cdots & 0 & b_2\\
\vdots & \vdots & \ddots & \vdots & \vdots\\
0 & 0 & \cdots & P_{K_1} & b_{K_1-1}\\
-P_{K_2} & -P_{K_2} & \cdots & -P_{K_2} & b_{K_1}
\end{pmatrix}.
\]
By expanding the determinant of $\boldsymbol F_2$
along its last column, we have
$$
\det(\boldsymbol F_2)
=\sum_{i=1}^{K_1}b_i\frac{Q}{P_{i+1}}=1.
$$
Let $\boldsymbol G_2=\boldsymbol F_2^{-1}$ and
$\boldsymbol g$ be the last row of $\boldsymbol G_2$.
Then, the precoder $\boldsymbol G$ is designed as
\[
\boldsymbol G=
\begin{pmatrix}
(-1)^{K_1-1}\boldsymbol g\\
\boldsymbol G_2
\end{pmatrix}.
\]
Since $\boldsymbol G_1$ is obtained by moving the last
row of $\boldsymbol G_2$ to its first row and multiplying
this row by $(-1)^{K_1-1}$, we have
$\det(\boldsymbol G_1)=\det(\boldsymbol G_2)=1$.
Thus, both $\boldsymbol G_1$ and $\boldsymbol G_2$
are unimodular.
    
Then, similar to the  derivations in the preceding
section when $K_1=2$, for each $N_i$,
    $i=1,2,...,K_1$, we can get two congruence equations
    \begin{align}
      N_i& = n_{i1}P_1P +r_{i1},\label{3.15}\\
      N_i& = n_{i2}P_1P_{i+1} +r_{i2},\label{3.16}
      \end{align}
    where, for $k=1,2$,  $n_{ik}$ are the folding integers,
    and $r_{ik}$ are the remainders of some linear combinations
    of remainders $\tilde{r}_j$ with  coefficients
    $f_{ij}^{'}$ and     $f_{ij}^{''}$ from matrices ${\bf F}_1$ and
    ${\bf F}_2$ 
    modulo $P_1P$ and $P_1P_{i+1}$, respectively,
    similar to (\ref{3.5}), (\ref{3.7}), (\ref{3.9}) and (\ref{3.11}).
    By applying CRT to the system of congruence equations (\ref{3.15}) and
    (\ref{3.16}), the dynamic range of uniquely determinable $N_i$ is 
    $PP_1P_{i+1}=MP_{i+1}>M\geq M_j$ for $1\leq j\leq K_2$.
    Therefore, each $N_i$ can be uniquely determined in average
    by using  $1+\frac{1}{K_1}$
    remainders $\tilde{r}_j$  and $N_i$ can be
    larger than all moduli, $M, M_1, ..., M_{K_2}$.
    Thus, when $K_1$ goes large, the number of remainders
     needed to recover an integer approaches $1$. 
    
        \section{Conclusion}\label{sec5}
        In this paper, we have positively answered the question whether
        it is possible to use a fractional
        multiple of remainders 
        in average to determine an integer, 
        where the unknown integer is larger than all the moduli.
        We have approached this question by first 
        using a $K_2\times K_1$ precoder with $K_2>K_1$ 
        to $K_1$ input integers, which produces
        $K_2$ output integers, and then by taking the $K_2$ remainders
        of these output integers, which is called
        precoded remaindering. For a fixed set of moduli,
        by properly designing the precoder we are able to
        get multiple new congruence equations for each unknown
        integer and thus can apply the traditional CRT to these
        systems of congruence equations to determine the unknown
        integers, and furthermore, their dynamic ranges can be
        all larger than all the moduli. The method is named
        Frac-CRT in general. Such designs for $K_2=K_1+1$ for any
        integer $K_1>1$ 
        have been presented. This design tells that 
        one only needs in average 
        a fractional  multiple, 
        $1+\frac{1}{K_1}$, remainders 
        to determine an integer that may be larger than all the moduli,
        in contrast to the conventional integer multiple, at least
        $2$,  remainders  needed. 
        Thus, with Frac-CRT it is expected
        to use less remainders 
        to recover large integers, which, we think,
        is  fundamental
        and
        may have many potential applications in, for example, 
        sensor networks and distributed storage.


\end{document}